\documentclass[pmlr]{jmlr}

\usepackage{booktabs}
\usepackage{xeCJK}
\usepackage{siunitx}

\newcommand{\toolname}{JyutFit}

\jmlrvolume{354}
\jmlryear{2027}
\jmlrworkshop{EAIM2027 at AAAI}

\title[JyutFit: Tone--Melody Fit Beyond 0243]{JyutFit: Measuring Tone--Melody Fit in Cantopop Beyond the 0243 Ladder}

\author{\Name{Candy Xie} \Email{px458@nyu.edu}\\
  \addr New York University}

\editors{K. Bhandari, S. Zheng, J. Shier, D. Herremans, S. Colton}

\begin{document}

\maketitle

\begin{abstract}
Cantonese lyricists must align lexical tones with melodic pitch to prevent misheard words.
The 0243 ladder is a rule that groups the six Cantonese tones onto four pitch levels, and it is used by lyricists and AI lyric tools.
We test whether 0243 predicts that the melody rises, holds, or falls between neighboring syllables in a corpus of 105 released Cantopop songs.
The ladder predicts melodic direction in 80.4\% of held-out pairs, while the measured pair table reaches 81.9\%, a gain of +1.5 points (95\% CI +0.5 to +2.5).
However, the ladder fails to capture interval distance (tone~4 sits 2.97 semitones below tone~6), and same-rung pairs do not always hold: at the top rung the melody tends to fall, and at the bottom rung it tends to rise, toward the middle of the song's range.
We build \toolname{}, a writing assistant that flags rule violations and suggests a note change first, then dictionary words that fit the tones, instead of generating lyrics for the writer.
\end{abstract}

\section{Introduction}
\label{sec:intro}

Cantonese is a tonal Chinese language: the same syllable said in a different
tone becomes a different word. Take the syllable ``si'': in tones 1 to 6 it
means 詩 (poetry), 史 (history), 試 (try), 時 (time), 市 (market), and 事
(matter). While traditional descriptions count 9 tones, the 3 extra tones are the
``entering tones'' (入聲), syllables ending in -p, -t, or -k, such as 一 jat1,
百 baak3, and 六 luk6. Their pitch matches tones 1, 3, and 6, and only the short
final consonant differs, so they are not separate pitches. Jyutping, the
romanization used in the corpus, writes them as tones 1, 3, and 6. Hence, we use
the 6-tone system \citep{bauer1997modern}.
In Cantonese popular music, known as Cantopop, singing creates a conflict
between the pitch a word's tone needs and the pitch the melody gives it.
Because the melody fixes the pitch, a word whose tone does not fit the notes
can be heard as a different word, a problem lyricists call 倒字 (dou2 zi6,
literally ``inverted character''). Since singers transpose songs to their own
range, what keeps a lyric intelligible is not the fixed pitches of the melody
but the relative movement between neighboring syllables \citep{wong2002lyrics}.

Traditionally, lyricists rely on the 0243 ladder \citep{huang1989}, which
groups the six tones onto four pitch levels (\tableref{tab:0243}). To our
knowledge, its pair-by-pair predictions have not been tested against a corpus
of professionally written songs with each syllable aligned to its notes. The
largest prior study, \citet{yang2021}, aligned about 750 songs from audio and
measured overall agreement between melody and speech contours, not the
prediction for each tone pair. We ask how well the 0243 ladder holds
in Cantopop, and what it misses. The answers are that the ladder predicts the direction of the melody
(rise, hold, or fall) between neighboring syllables 80.4\% of the time, but it
misses the distance the melody moves and what happens between two tones on the
same rung.

A sung lyric should have two qualities. It should be \emph{intelligible}: a
listener hears the intended words. It should also be \emph{well-formed}, or
singable: its tone movement follows the norms that native listeners are used
to. Rather than measuring either quality with listeners, we use a corpus
proxy. Songs by professional lyricists that were commercially released have
largely passed both tests, so a tone--melody pattern that recurs across them is
treated as acceptable, and one that rarely occurs as a likely problem. All of
our evidence comes from published transcriptions of these songs, and the study
involves no human participants (Section~\ref{sec:limits}).

This matters because AI systems for Cantonese lyric composition use 0243 for
generation. ToneCraft \citep{cheng-etal-2025-tonecraft} builds 0243 into both
its training loss and its harmony metric, and ARIA
\citep{li2026ariaaudiodrivenmelodytonerelation} predicts 0243 sequences from
singing audio and then writes lyrics to fit them. Wherever 0243 is wrong, the
generated lyrics inherit the mismatch, and because these systems also score
their output with 0243, they cannot detect it.

Our contributions are:
\begin{enumerate}
  \item a held-out corpus test of the 0243 ladder on 105 songs, tone pair by
  tone pair;
  \item what it misses: distance and same-rung pairs;
  \item evidence consistent with a pull from register, from both neighboring
  syllables and melismas;
  \item a checker that flags mismatches and suggests words that fit, instead of writing lyrics.
\end{enumerate}

\begin{table}[t]
\centering
\caption{The 0243 ladder, low to high \citep{huang1989}. Each code is a digit whose
Cantonese name carries that rung's tone: 零 ling4, 二 ji6, 四 sei3, 三 saam1.}
\label{tab:0243}
\begin{tabular}{cll}
\toprule
Code & Tones & Example \\
\midrule
0 & 4    & 時 si4 \\
2 & 6    & 事 si6 \\
4 & 3, 5 & 試 si3, 市 si5 \\
3 & 1, 2 & 詩 si1, 史 si2 \\
\bottomrule
\end{tabular}
\end{table}

\section{Background and Related Work}
\label{sec:background}

Linguistics and musicology have studied how Cantonese melodies follow tones.
\citet{chan1987tone} grouped the tones into three pitch levels and found that in
six songs, the melody's movement followed the tones. \citet{wong2002lyrics} ran a
listening experiment and found that listeners understood sung words from whether
the notes went up or down. \citet{ho2006ot} used Optimality Theory, a formal
linguistic framework, to model the tone--melody mapping in Cantopop.
\citet{schellenberg2012language} asked whether language determines music across
many tone languages. \citet{lichoi2016} compared singing tones in Cantonese opera
and pop songs. \citet{yang2021} analyzed about 750 songs from audio recordings and
measured overall agreement between melody and speech contours.
\citet{kirby2023comparative} compared how Mandarin and Cantonese pop songs set
their lyrics to melody. Unlike these studies, we measure each tone pair on 105
songs with every syllable aligned to its notes.

Existing tools include Canto-0243 \citep{canto0243}, which finds words by tone code but knows nothing about melody. We use the corpus of \citet{lee2020corpus}: 105 Cantopop songs in Humdrum format, with every note aligned to its lyric and Jyutping, released under CC BY 4.0.

AI systems now write Cantonese lyrics. ToneCraft \citep{cheng-etal-2025-tonecraft} builds 0243 into its training, ARIA \citep{li2026ariaaudiodrivenmelodytonerelation} predicts 0243 sequences from singing audio, and other systems generate lyrics from a melody \citep{tian2023unsupervisedmelodytolyricgeneration,liu2024agentdrivenlargelanguagemodels}. REFFLY \citep{zhao2025refflymelodyconstrainedlyricsediting} edits lyrics to fit a melody. These systems write or rewrite the lyrics for the writer. By contrast, our tool is designed to encourage writers to write creatively while it checks their work, instead of generating lyrics for them. Because ToneCraft and ARIA build on 0243, our test of the rule matters for them: it predicts the direction of the melody about 80\% of the time, but it misses distance and same-rung pairs.

\section{Corpus Analysis}
\label{sec:corpus}

The corpus \citep{lee2020corpus} has 105 songs from 2000 to 2020, five per year. Of its 38,317 rows with lyrics, 440 (English words and vocables) have no Jyutping and are excluded, which leaves 37,877 sung syllables and 37,772 neighboring pairs. Only 81 pairs (0.21\%) bridge a removed word. Rests and tied notes are not counted as syllables.

Each syllable's pitch $p_i$ is the MIDI pitch, in semitones, of its first note.
The height of tone $t$ is its mean offset from the median pitch of the song,
\begin{equation}
h_t = \frac{1}{|S_t|} \sum_{i \in S_t} \bigl(p_i - \tilde{p}_{\mathrm{song}(i)}\bigr),
\label{eq:height}
\end{equation}
where $S_t$ is the set of syllables with tone $t$ and $\tilde{p}$ is the median
pitch of the song, which removes key and singer range. The direction of the
melody between neighboring syllables is
\begin{equation}
d_i = \operatorname{sgn}(p_{i+1} - p_i) \in \{+1, 0, -1\},
\label{eq:dir}
\end{equation}
for rise, hold, and fall. Proportions are reported with 95\% Wilson intervals
\citep{wilson1927}, which stay inside $[0, 1]$ for rates near 100\%. Intervals on
tone heights come from a bootstrap that resamples whole songs, since syllables
within one song are not independent. A melisma's direction compares its last
note with its first. A tone pair is \emph{hard} if one direction occurs in at
least 80\% of its instances, $\max_{d} P(d \mid t_1, t_2) \ge 0.8$, and
\emph{free} otherwise.

\begin{figure}[t]
\centering
\includegraphics[width=\linewidth]{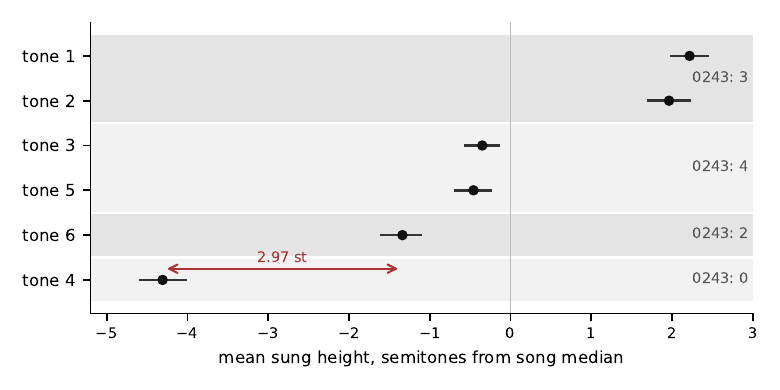}
\caption{Mean sung height per tone, with 95\% song-bootstrap confidence intervals; shaded horizontal bands are the traditional 0243 rungs. The measured ordering matches the 0243 ladder, but tone~4 sits 2.97 semitones below tone~6, a gap that a ladder of ordered rungs cannot express.}
\label{fig:heights}
\end{figure}

Tone heights (\figureref{fig:heights}) are tone 1 +2.22, tone 2 +1.96, tone 3 $-$0.35, tone 5 $-$0.46, tone 6 $-$1.34, tone 4 $-$4.31. The ordering matches 0243, including tone 5 with tone 3. The figure shows a 95\% interval for each height.

What the ladder misses first is distance. Tone 4 is 2.97 semitones below tone 6, the largest gap between neighbors. From tone 4 to tone 1, the melody rises in 97.1\% of cases (n = 725), and the median rise is 8 semitones.

It also misses same-rung pairs, where 0243 predicts that the melody holds (\tableref{tab:samerung}). The middle tones do hold: 3$\to$5 75.0\% (n = 716), 5$\to$3 72.8\% (n = 765), 6$\to$6 76.0\% (n = 1,422). However, the edges drift: 1$\to$2 falls 57.8\% (n = 1,437), 1$\to$1 falls 51.4\% (n = 2,946), 4$\to$4 mostly holds (53.5\%), but rises outnumber falls about four to one (37.7\% vs 8.9\%). A stronger result holds across all 10 same-rung pairs: when the melody does not hold, it moves toward the song's median pitch.

One explanation is a pull toward the middle of the range: melodies tend to return toward the center of their range \citep{vonhippel2000}, so high tones get pulled down and low tones get pulled up. Melismas give a second test of this pull, because within a melisma we can see which way the melody moves when a tone is pulled up or down. A melisma is one syllable sung over several different notes. Tied notes, which continue the same pitch across a beat or bar line, are not counted. Melismas occur in 2.6\% of syllables (1,003). The clearest case is tone 2: in speech it rises, but its melismas fall 92.6\% of the time (n = 217). Tone 1 melismas fall 98.0\% of the time, while tone 4 melismas rise 75.8\% (n = 33, small). Across the six tones, a tone's height and the direction of its melismas are strongly correlated ($r = -0.898$, $p \approx 0.015$), although this rests on only six points and tone 4's rate on 33 melismas. The register test supports this for tone 1: from tone 1 to tone 1, the melody falls 55.4\% of the time above the song's median but only 39.0\% below. Tone 4 shows no such difference, so the pull is clearest at the top of the range.

Finally, 23 of the 36 tone pairs are hard, moving one way at least 80\% of the time (\tableref{tab:pairs}). All 10 same-rung pairs are free, and only 3 cross-rung pairs are.

\begin{table}[t]
\centering
\caption{Most common melodic direction between adjacent sung syllables, by tone pair
(row = first tone, column = second), with its share in percent. Bold: one direction
covers at least 80\% of cases (23 of 36 pairs). Tones ordered high to low by
measured height. Same-rung pairs are broken down in Table~\ref{tab:samerung}.}
\label{tab:pairs}
\begin{tabular}{ccccccc}
\toprule
 & \multicolumn{6}{c}{second tone} \\
first & 1 & 2 & 3 & 5 & 6 & 4 \\
\midrule
1 & $\downarrow$51 & $\downarrow$58 & \textbf{$\downarrow$97} & \textbf{$\downarrow$96} & \textbf{$\downarrow$81} & \textbf{$\downarrow$92} \\
2 & $\downarrow$44 & $\downarrow$47 & \textbf{$\downarrow$96} & \textbf{$\downarrow$94} & $\downarrow$76 & \textbf{$\downarrow$89} \\
3 & \textbf{$\uparrow$91} & \textbf{$\uparrow$89} & $\rightarrow$78 & $\rightarrow$75 & \textbf{$\downarrow$93} & $\downarrow$79 \\
5 & \textbf{$\uparrow$93} & \textbf{$\uparrow$94} & $\rightarrow$73 & $\rightarrow$77 & \textbf{$\downarrow$93} & $\downarrow$74 \\
6 & \textbf{$\uparrow$92} & \textbf{$\uparrow$87} & \textbf{$\uparrow$98} & \textbf{$\uparrow$97} & $\rightarrow$76 & \textbf{$\downarrow$87} \\
4 & \textbf{$\uparrow$97} & \textbf{$\uparrow$97} & \textbf{$\uparrow$97} & \textbf{$\uparrow$96} & \textbf{$\uparrow$98} & $\rightarrow$53 \\
\bottomrule
\end{tabular}
\end{table}

\begin{table}[t]
\centering
\caption{Pairs that 0243 places on the same rung, where it predicts a held note.
Percent of cases in which the melody rises, holds or falls.}
\label{tab:samerung}
\begin{tabular}{lrrrr}
\toprule
Pair & Rise & Hold & Fall & $n$ \\
\midrule
1$\to$1 & 5.2 & 43.5 & 51.4 & 2{,}946 \\
1$\to$2 & 5.3 & 36.9 & 57.8 & 1{,}437 \\
2$\to$1 & 13.9 & 41.8 & 44.3 & 1{,}370 \\
2$\to$2 & 9.5 & 43.3 & 47.2 & 608 \\
3$\to$3 & 15.8 & 77.8 & 6.4 & 1{,}075 \\
3$\to$5 & 19.4 & 75.0 & 5.6 & 716 \\
5$\to$3 & 18.9 & 72.8 & 8.2 & 765 \\
5$\to$5 & 19.9 & 76.9 & 3.2 & 598 \\
6$\to$6 & 13.7 & 75.9 & 10.3 & 1{,}422 \\
4$\to$4 & 37.7 & 53.5 & 8.9 & 1{,}511 \\
\bottomrule
\end{tabular}
\end{table}

\section{Held-Out Evaluation}
\label{sec:eval}

For the held-out evaluation, the task is to predict whether the melody rises, holds, or falls between neighboring syllables. The songs are split into five folds, each with a different set of songs. The split is by song rather than by syllable, so that no melody appears in both the training and test sets. A separate split by time follows below.

We compare four predictors: a majority guess, the 0243 ladder, measured heights, and the measured pair table. Heights and 0243 make identical predictions on all 36 tone pairs, because of the 0.5-semitone deadband in \eqref{eq:levels}.

Each predictor maps a tone pair $(t_1, t_2)$ to a direction $\hat{d}$. The 0243
predictor is $\hat{d} = \operatorname{sgn}(r_{t_2} - r_{t_1})$, where $r_t$ is the
rung of tone $t$ (\tableref{tab:0243}). The heights predictor uses the training
heights from \eqref{eq:height} with a deadband,
\begin{equation}
\hat{d} =
\begin{cases}
\operatorname{sgn}(h_{t_2} - h_{t_1}) & \text{if } |h_{t_2} - h_{t_1}| \ge 0.5,\\
0 & \text{otherwise.}
\end{cases}
\label{eq:levels}
\end{equation}
The pair table predicts the direction most often seen for $(t_1, t_2)$ in the
training songs, and the majority baseline always predicts the most common
direction. Accuracy on the held-out songs of fold $k$ is
\begin{equation}
\mathrm{acc}_k = \frac{1}{|P_k|} \sum_{i \in P_k} \mathbb{1}\bigl[\hat{d}(t_i, t_{i+1}) = d_i\bigr],
\label{eq:acc}
\end{equation}
where $P_k$ is the set of neighboring pairs in those songs, and we report the
mean over the five folds.

\tableref{tab:heldout} shows the results: majority 40.65\%, 0243 80.36\%, heights 80.36\%, and pair table 81.85\%. The pair table beats 0243 by 1.48 points and wins in all 5 folds. While the 0243 ladder performs strongly on predicting the direction of the melody, the gain is relatively small, and the value of our data lies in what the 0243 ladder does not express (Section~\ref{sec:corpus}).

As a robustness check, we built the pair table from songs before 2015 and tested it on songs from 2015 to 2020 (\tableref{tab:timesplit}). 0243 scored 80.05\% and the pair table 81.50\%. We also checked whether the violation rate changed over the years, using the same rules for every year. It drifted slightly upward, by 0.52 points per decade, but the trend is not significant ($r = 0.42$, $t = 2.01$, df $= 19$, $p \approx 0.06$). Adding register to the pair table did not help (81.68\% vs 81.85\%).
The trend is the least-squares slope of the yearly violation rate on year
(2000 to 2020, 21 points), tested with $t = r\sqrt{(n-2)/(1-r^2)}$.

\begin{table}[t]
\centering
\caption{Predicting whether the melody rises, holds or falls between adjacent sung
syllables (37{,}772 pairs). Five-fold cross-validation split by song, fixed seed.
$\Delta$ is the mean per-fold difference from 0243 in percentage points, with the
number of folds in which the predictor beat 0243.}
\label{tab:heldout}
\begin{tabular}{lccc}
\toprule
Predictor & Accuracy (\%) & Fold range & $\Delta$ vs.\ 0243 \\
\midrule
Majority class & 40.65 & 40.0--41.6 & -- \\
0243 ladder & 80.36 & 77.9--81.8 & -- \\
Measured tone heights & 80.36 & 77.9--81.8 & +0.00 (0/5 won, 5 tied) \\
Measured pair table & 81.85 & 80.0--82.7 & +1.48 (5/5 won) \\
\bottomrule
\end{tabular}
\end{table}

\begin{table}[t]
\centering
\caption{Older songs predict newer ones. Time split: trained on 2000--2014 (75 songs),
tested on 2015--2020 (30 songs), against five-fold cross-validation.}
\label{tab:timesplit}
\begin{tabular}{lcc}
\toprule
Predictor & 5-fold CV (\%) & Time split (\%) \\
\midrule
0243 ladder         & 80.36 & 80.05 \\
Measured pair table & 81.85 & 81.50 \\
\bottomrule
\end{tabular}
\end{table}

\section{Designing \toolname{} for Agency}
\label{sec:tool}

The tool offers four modes, each starting from what the writer already has. \texttt{check} starts from lyrics plus a melody and reports where they clash. \texttt{contour} starts from lyrics and drafts a melody shape. \texttt{fit} starts from a melody and suggests phrases. \texttt{words -{}-fits} suggests words that fit a given spot.

The suggestions are real words and phrases attested in the corpus, never generated. \texttt{fit} offers whole phrases first and flags single characters for the writer's judgment. The tool flags breaks of the 23 hard rules and rare moves that occur under 6\% of the time, and the writer decides how to proceed.

For example, take the line 我唱得不夠動人 (``I don't sing movingly enough'') from 《K歌之王》 (lyrics 林夕, music 陳輝陽). With its real melody, \texttt{check} reports no violations. If we bend the last note upward, so that 動人 (tones 6 to 4) rises by 3 semitones instead of falling by 4, \toolname{} flags the pair and shows its evidence (\figureref{fig:example}): in 1,411 corpus examples, the melody from tone 6 to tone 4 falls, with a median of $-2$ semitones. \texttt{fit} then suggests replacements that fit the bent melody, such as 情人, 愛人, and 無人. Every suggestion fits the tones, but most do not make sense in the line: 我唱得不夠情人 is not a sentence a writer would keep. Only the writer can judge meaning, and the writer may also choose to fix the melody instead of the words. This is why \toolname{} offers hints rather than lyrics.

\begin{figure}[t]
\centering
\small
\begin{verbatim}
   我  ngo5    D3    .            X 動人 (tone 6->4) should fall;
   唱  coeng3  E3   +2              this melody rises. Corpus median
   得  dak1    F#3  +2              -2 semitones over 1411 examples.
   不  bat1    E3   -2
   夠  gau3    D3   -2            fit: 動人 -> 情人 (29x), 愛人 (16x),
   動  dung6   C#3  -1                       無人 (16x), ...
 X 人  jan4    E3   +3
\end{verbatim}
\caption{\texttt{check} and \texttt{fit} on a line from 《K歌之王》 with its last note bent upward (A2 to E3). The flag cites the corpus evidence, and the suggestions fit the tones but leave meaning to the writer.}
\label{fig:example}
\end{figure}

There is no model inside, so every hint, from a melody check to a word suggestion, can be traced back to the songs it came from. The tool also has zero dependencies, so it runs anywhere. It is designed to encourage songwriters to write in their own words, using the tool as a check rather than a ghostwriter. We have not yet tested this with writers (Section~\ref{sec:conclusion}).

\section{Checker Validity}
\label{sec:validity}

A rule violation is a neighboring pair in a real song that breaks a hard rule. On held-out songs, with rules learned from the training folds only, 4.16\% of pairs break a hard rule (3.52\% to 5.23\% across folds). With rules learned from the whole corpus, the in-sample rate is 3.91\%.

We also ran a planted-error test with 200 rounds. No person listened: in each round, a script took a real phrase of 6 to 9 syllables and, half of the time, moved one note 2 to 4 semitones the wrong way to break a hard rule. The checker then judged each phrase. It caught all 110 bent phrases, which is expected by construction, since each bend breaks a rule the checker enforces. The informative number is the false-alarm rate: it flagged 21 of the 90 real phrases as broken (23.3\%), giving $d' = 3.33$. These false alarms reflect real songs, since 22.9\% of real phrases (148 of 646) already contain a hard-rule break. This is why the tool gives hints rather than verdicts.

Sensitivity is
\begin{equation}
d' = z(H) - z(F), \qquad
H = \frac{\text{hits} + 0.5}{n_{\text{bent}} + 1}, \quad
F = \frac{\text{false alarms} + 0.5}{n_{\text{real}} + 1},
\label{eq:dprime}
\end{equation}
where $z$ is the inverse of the standard normal distribution and the $+0.5$
and $+1$ are the log-linear correction \citep{hautus1995}, needed because a
hit rate of 110/110 would otherwise give an infinite $d'$.

\section{Limitations and Ethics}
\label{sec:limits}

Matching corpus norms is, by design, only a proxy for intelligibility and well-formedness. We chose a corpus study as the first step, so without a listener study we cannot yet say whether the moves the checker flags are the ones listeners actually mishear. Common is also not always correct: even in hit songs, about 4\% of neighboring pairs break a hard rule.

The corpus consists only of mainstream hits up to 2020, with 60\% of the lyrics written by two lyricists (林夕 with 35 songs, 黃偉文 with 28 songs), so some patterns may reflect their personal style. English and code-switched lyrics are excluded, although code-switching is common in newer Cantopop, and the lyrics are mostly in written-style Cantonese rather than colloquial speech.

We also did not consider the composer. In Cantopop the melody is commonly written first (先曲後詞, sin1 kuk1 hau6 ci4), and the lyricist fits the words to it, so the patterns we measure may partly reflect composers' melodic habits rather than how tones work alone. The corpus has 57 composers for 105 songs, with no composer writing more than 9 songs, so composer style is less concentrated than lyricist style. Still, we did not separate composer habits from tone effects, and because folds are split by song, the same composer can appear in both training and test songs.

In method, 12.7\% of pairs span a rest, and a rest often marks a breath, so those pairs add noise. The folds are split by song, not by artist, so the same lyricists appear in training and test songs, which makes the held-out scores somewhat optimistic. The register test held only for tone 1.

On ethics, the corpus is licensed under CC BY 4.0, and the study involves no human participants. The tool shares only derived statistics, and its suggestions are short words and phrases. Because those phrases come from copyrighted lyrics, they are kept short. The tool is designed to give suggestions rather than generate lyrics, so that the writer keeps control of the creative process, although we have not yet tested this with writers.

\section{Conclusion and Future Work}
\label{sec:conclusion}

We found that the 0243 ladder predicts the direction of the melody about 80\% of the time, and that a table measured from real songs does slightly better (81.85\%). The larger gain is in what the measurements show beyond 0243: distance, same-rung pairs, and a pull from register. Our tool builds on these measurements to give writers hints rather than lyrics.

For future work, a writer user study would test whether the tool actually supports writers. The corpus could be extended to colloquial, code-switched, and post-2020 songs, and the analysis could separate lyricist and composer style. The tool could add a composer function, such as melody or chord suggestions for a given lyric. The checker could also be used to score AI lyric generators. Finally, a model such as a transformer could test whether context beyond the neighboring syllable predicts the direction of the melody.

\acks{This project was assisted by LLM usage in code, analysis, and copyediting, such as grammar and syntax fixes.}

\bibliography{eaim}

\end{document}